\documentclass{article}
\usepackage{arxiv}
\usepackage{amsmath,amsthm,mathtools,amssymb,amsfonts,bm}
\usepackage{graphicx}
\usepackage{booktabs}
\usepackage{tabularx}
\usepackage{multirow}
\usepackage{enumitem}
\usepackage{comment}
\usepackage{orcidlink}
\usepackage[round,authoryear]{natbib}
\usepackage{hyperref}
\usepackage{microtype}
\usepackage{placeins}
\hypersetup{
  colorlinks=true,
  linkcolor=blue,
  citecolor=blue,
  urlcolor=blue,
  pdftitle={High-Dimensional Semi-Supervised Classification under Informative Label Missingness},
  pdfauthor={Jinran Wu, You-Gan Wang and Geoffrey J. McLachlan},
  pdfkeywords={semi-supervised learning; high-dimensional classification; factor analysis; informative label missingness; generalized EM}
}
\newcommand{\E}{\operatorname{E}}
\newcommand{\Var}{\operatorname{Var}}
\newcommand{\logit}{\operatorname{logit}}
\newcommand{\en}{e}
\newcommand{\tr}{\operatorname{tr}}
\newcommand{\diag}{\operatorname{diag}}
\newcommand{\rank}{\operatorname{rank}}
\newcommand{\col}{\operatorname{col}}
\newcommand{\btheta}{\bm{\theta}}
\newcommand{\bxi}{\bm{\xi}}
\newcommand{\bmu}{\bm{\mu}}
\newcommand{\bSigma}{\bm{\Sigma}}
\newcommand{\bPsi}{\bm{\Psi}}
\newcommand{\bLambda}{\bm{\Lambda}}
\newcommand{\ba}{\bm{a}}
\newcommand{\by}{\bm{y}}
\newcommand{\bY}{\bm{Y}}
\newcommand{\bU}{\bm{U}}
\newcommand{\bs}{\bm{s}}
\newcommand{\bS}{\bm{S}}
\newcommand{\bK}{\bm{K}}
\newcommand{\trans}{^{\mathsf T}}

\newtheorem{theorem}{Theorem}
\newtheorem{proposition}[theorem]{Proposition}

\theoremstyle{remark}

\newcounter{algorithm}
\newenvironment{algorithmblock}[1]{%
  \refstepcounter{algorithm}\par\medskip
  \noindent\begin{minipage}{\linewidth}
  \hrule\smallskip
  \textbf{Algorithm \thealgorithm.} #1\par\smallskip
  \begin{enumerate}[leftmargin=2.2em,label=\arabic*:,itemsep=2pt,topsep=2pt]
}{%
  \end{enumerate}\smallskip\hrule
  \end{minipage}\par\medskip
}

\begin{document}

\title{High-Dimensional Semi-Supervised Classification under Informative Label Missingness}
\author{Jinran Wu\orcidlink{0000-0002-2388-3614} \quad You-Gan Wang\orcidlink{0000-0003-0901-4671} \quad Geoffrey J McLachlan\orcidlink{0000-0002-5921-3145}\thanks{Corresponding author: \href{mailto:g.mclachlan@uq.edu.au}{g.mclachlan@uq.edu.au}}\\ The University of Queensland, St Lucia 4072 Australia}
\renewcommand{\shorttitle}{Informative-Label Semi-Supervised Learning}
\renewcommand{\headeright}{Wu et al.}

\date{}

\maketitle

\begin{abstract}
In semi-supervised learning (SSL), the pattern of missing class labels can provide information about a classifier when label availability depends on classification uncertainty. Direct implementation of the entropy-based missing-at-random (MAR) framework of \citet{ahfock2020apparent} is difficult when the feature dimension $p$ is large relative to the sample size $n$. We extend this framework using a Gaussian factor model with shared loadings and diagonal residual covariance. Both the posterior class probabilities and the entropy-dependent missingness mechanism depend on the observed features through a common $k$-dimensional factor score, where $k\ll p$. This representation preserves Bayes' rule under the assumed model and avoids inversion of $p\times p$ covariance matrices. We develop a generalized expectation--maximization (GEM) algorithm for the full observed-data likelihood. Across 32 simulation settings, spanning $n=100$--$800$ and $p=100$--$2000$, the proposed estimator achieves relative efficiencies of $1.044$--$2.299$ against a fully labelled benchmark in the 31 informative-missingness settings. 
In a cortical interneuron classification study ($n=304$, $p=800$), the minimum mean cross-validation error rates are $8.36\%$ for the proposed estimator, $8.88\%$ for the fully labelled benchmark and $9.40\%$ for the estimator ignoring missingness.

\end{abstract}

\keywords{semi-supervised learning \and high-dimensional classification \and factor analysis \and informative label missingness \and observed-data likelihood \and generalized EM algorithm}

\section{Introduction}

Semi-supervised learning (SSL) aims to construct a classifier from a partially classified training sample, in which class labels are observed for only a subset of the feature vectors. This setting arises when feature measurements are readily available but obtaining reliable class labels is costly, time-consuming, or difficult. From a statistical perspective, SSL can be formulated in terms of finite mixture models, with classifiers commonly estimated using the expectation--maximization (EM) algorithm \citep{mclachlan1975iterative,o1978normal,van2020survey,gomes2023survey,dempster1977maximum,mclachlan2000finite,mclachlan2008algorithm,mclachlan2019finite}. In addition to exploiting the information in unlabelled feature vectors, an important consideration is whether the pattern of label availability itself contains information relevant to classification. For example, observations near a decision boundary may be more difficult to classify reliably than those lying well within a class. In such circumstances, the absence of a class label may reflect classification uncertainty rather than a purely random loss of information.

In this context, \citet{ahfock2020apparent} established an apparent paradox: when labels are more likely to be missing in regions of high classification uncertainty, a classifier estimated from a partially classified sample can, under suitable conditions, have a smaller expected error rate than one estimated from the corresponding completely classified sample. Their framework assumes two multivariate normal classes with a common covariance matrix and specifies a logistic model for label missingness linked to the entropy of the posterior class probabilities. \citet{ahfock2023semi} reviewed the statistical foundations of this approach, emphasizing the potential efficiency gains from explicitly incorporating informative label missingness into likelihood-based SSL. The pattern of label availability can provide an additional source of information about the classification rule, complementing the information in the observed class labels.

The distinction between missingness at random and ignorability is central to this framework. Let $M=1$ indicate that a class label is missing and $M=0$ that it is observed, and let $\bY$ and $Z$ denote the observed feature vector and class label, respectively. A mechanism satisfying
$
  \Pr(M=1\mid\bY,Z)=\Pr(M=1\mid\bY)
$
is missing at random (MAR), since, conditional on the observed features, missingness does not additionally depend on the unobserved class label \citep{rubin1976inference,schafer2002missing,mealli2015clarifying,molenberghs2014handbook}. An entropy-dependent MAR mechanism, however, need not be ignorable for likelihood inference. The posterior class probabilities, and hence their entropy, depend on the parameters of the class model. The distinctness-of-parameters condition required for standard likelihood ignorability is therefore not satisfied \citep{rubin1976inference,lu2004missing,ahfock2020apparent,ahfock2023semi}. The indicators of label availability may consequently provide additional information for estimation of the classifier. This perspective has motivated further statistical work on the explicit modelling of missing labels in SSL \citep{sportisse2023labels,lyu2024semi,liao2026semi,wu2026informative}. \citet{wang2026uncertainty} develop a general information-theoretic framework for uncertainty-dependent label missingness and relate the information decomposition to excess classification risk.

Our focus is the construction and estimation of a factorized entropy-based MAR model for high-dimensional classification. Although the earlier Gaussian discriminant formulation provides a statistical basis for exploiting informative label missingness, its direct implementation with unrestricted covariance matrices becomes challenging when the feature dimension $p$ is large relative to the sample size $n$. Even with a common within-class covariance matrix, a Gaussian discriminant model requires $p(p+1)/2$ covariance parameters. When $p\geq n$, the centred empirical covariance matrix is singular, and conventional covariance estimation and inversion can become unstable. These difficulties also affect the missingness model, since evaluation of the entropy-dependent missing-label probabilities requires repeated calculation of posterior class probabilities. Thus, in the regime $p\gg n$, an extension of the original framework needs both a parsimonious class model and a tractable representation of the relationship between classification uncertainty and label availability.

Factor-analytic mixture models provide an established means of representing high-dimensional covariance structures through low-rank components and simpler residual variation \citep{ghahramani1996mfa,mclachlan2000mfa,mclachlan2003mfa,tipping1999mppca,mcnicholas2008parsimonious,baek2010common,bouveyron2014review}. Related factor mixture formulations characterize population heterogeneity in a common latent space \citep{montanari2010hfma,viroli2010mfma}. We build on these factor representations to develop a joint model for classification and informative label missingness. The key requirement is a low-dimensional representation that retains the posterior class probabilities and, consequently, their entropy.

We introduce a Gaussian factor model in which, conditional on class membership, a $k$-dimensional latent factor has a class-specific mean, while a common loading matrix and diagonal residual covariance generate the $p$ observed features, with $k\ll p$. Under this structure, class separation is confined to the factor-loading space. Both the posterior class probabilities and their Shannon entropy depend on the observed features through the same $k$-dimensional, noise-adjusted factor score. This representation preserves Bayes' rule under the assumed model and permits evaluation of the posterior probabilities and the entropy-dependent MAR mechanism using low-dimensional matrix operations. Embedding the factor representation in the full observed-data likelihood allows the observed pattern of label availability to contribute to estimation of the class-model parameters.

The contributions of this paper are threefold. First, we formulate a high-dimensional extension of the entropy-based MAR framework through a shared latent-factor representation and derive the full observed-data likelihood. For a fixed factor dimension and number of classes, the number of class-model parameters grows linearly rather than quadratically in $p$. Second, we establish the posterior-preserving property of the factor score, characterize the additional information supplied by the missing-label indicators, and develop a generalized EM (GEM) algorithm that retains the dependence of the missingness model on the class-model parameters. The principal likelihood calculations involve diagonal operations, $p\times k$ matrix products, and $k\times k$ Cholesky solves, avoiding the inversion of $p\times p$ covariance matrices. Third, we investigate finite-sample classification performance in 32 simulation configurations with $n$ ranging from 100 to 800, $p$ up to 2000, varying missingness informativeness and fitted factor dimension, and examine a high-dimensional application involving expert assessments of cortical interneurons. We compare the proposed full-likelihood estimator (Full) with an estimator that ignores the missingness mechanism (IG) and a fully labelled benchmark (CC), all based on the same factor-model structure. Full and IG are fitted to identical partially classified samples, so their comparison assesses the contribution of the missingness term in the likelihood.

The remainder of the paper is organized as follows. Section~\ref{sec:model} introduces the statistical model and observed-data likelihood. Section~\ref{sec:theory} establishes the structural properties of the model, and Section~\ref{sec:estimation} develops the GEM algorithm. Section~\ref{sec:simulation} presents the Monte Carlo study, followed by the cortical interneuron application in Section~\ref{sec:interneuron}. Section~\ref{sec:discussion} discusses the implications and limitations of the proposed approach.

\section{Statistical model}\label{sec:model}

\subsection{Latent-factor discriminant model}

Let $Z\in\{1,\ldots,g\}$ denote the class label, with
\[
  \Pr(Z=i)=\pi_i,\qquad \pi_i>0,\qquad \sum_{i=1}^g\pi_i=1.
\]
For observation $j$, let $\bY_j\in\mathbb R^p$ be the feature vector and let $M_j=1$ if the class label is missing and $M_j=0$ if it is observed. The observed datum is
\begin{equation*}
\{\bY_j,M_j,(1-M_j)Z_j\}.
\end{equation*}
Write $m_j$ for the observed value of $M_j$. Let $z_{ij}=\mathbf{1}\{Z_j=i\}$ for observed labels and $z_{ij}=0$ for missing labels.

Let $\bU_j\in\mathbb R^k$ denote a latent factor vector, where $k\ll p$. Conditional on $Z_j=i$, assume
\begin{equation*}
  \bU_j\mid Z_j=i\sim N_k(\ba_i,\bm I_k),
  \qquad (i=1,\ldots,g),
\end{equation*}
and
\begin{equation*}
  \bY_j=\bmu+\bLambda\bU_j+\bm\varepsilon_j,
  \qquad
  \bm\varepsilon_j\sim N_p(\bm 0,\bPsi),
\end{equation*}
where $\bLambda$ is a $p\times k$ loading matrix and
\[
  \bPsi=\diag(\psi_1,\ldots,\psi_p),\qquad \psi_r>0.
\]
The residual vector is independent of $(\bU_j,Z_j)$. To remove latent location indeterminacy, we impose
\begin{equation}
  \sum_{i=1}^g\pi_i\ba_i=\bm 0.
  \label{eq:factor-centering}
\end{equation}

Integrating out $\bU_j$ gives
\begin{equation}
  \bY_j\mid Z_j=i
  \sim
  N_p(\bmu+\bLambda\ba_i,\bSigma),
  \qquad
  \bSigma=\bLambda\bLambda\trans+\bPsi.
  \label{eq:marginal-class}
\end{equation}
Hence the class mean difference satisfies
\begin{equation*}
  (\bmu+\bLambda\ba_i)-(\bmu+\bLambda\ba_h)
  =\bLambda(\ba_i-\ba_h)\in\col(\bLambda).
\end{equation*}
After accounting for factor rotations, the class model has
\begin{equation*}
  2p+pk+(g-1)k+(g-1)-\frac{k(k-1)}{2}
\end{equation*}
free parameters, compared with $gp+p(p+1)/2+(g-1)$ parameters for unrestricted class means and a common full covariance matrix. For fixed $g$ and $k$, the parameter count is linear in $p$.

\subsection{Low-dimensional posterior representation}

Let
\begin{equation}
  \bs(\by)
  =\bLambda\trans\bSigma^{-1}(\by-\bmu)
  \in\mathbb R^k,
  \qquad
  \bK=\bLambda\trans\bSigma^{-1}\bLambda.
  \label{eq:score-K}
\end{equation}
The class-specific discriminant score is
\begin{equation*}
  D_i(\by)
  =\log\pi_i+\ba_i\trans\bs(\by)
  -\frac{1}{2}\ba_i\trans\bK\ba_i.
\end{equation*}
Thus the posterior class probabilities are
\begin{equation}
  \tau_i(\by;\btheta)
  =\Pr(Z=i\mid\bY=\by)
  =\frac{\exp\{D_i(\by)\}}
  {\sum_{h=1}^g\exp\{D_h(\by)\}},
  \label{eq:posterior}
\end{equation}
where $\btheta=(\bm\pi,\bmu,\bLambda,\bPsi,\ba_1,\ldots,\ba_g)$ denotes the class-model parameter vector subject to \eqref{eq:factor-centering}, and $\bm\pi=(\pi_1,\ldots,\pi_g)\trans$.
We use the shorthand $\tau_{ij}=\tau_i(\by_j;\btheta)$.

Let
\begin{equation*}
  \bm C=\bm I_k+\bLambda\trans\bPsi^{-1}\bLambda.
\end{equation*}
By the Woodbury identity,
\begin{equation}
  \bSigma^{-1}
  =\bPsi^{-1}
  -\bPsi^{-1}\bLambda\bm C^{-1}
  \bLambda\trans\bPsi^{-1},
  \label{eq:woodbury}
\end{equation}
and hence
\begin{equation}
  \bs(\by)
  =\bm C^{-1}\bLambda\trans\bPsi^{-1}(\by-\bmu).
  \label{eq:lowdim-score}
\end{equation}
The determinant lemma gives
\begin{equation}
  \log|\bSigma|
  =\log|\bPsi|+\log|\bm C|.
  \label{eq:det-lemma}
\end{equation}
Thus, likelihood evaluation requires only diagonal operations and $k$-dimensional matrix solves.

\subsection{Entropy-based MAR mechanism}

For $g\geq2$, define the normalized Shannon entropy of the posterior class probabilities by
\begin{equation*}
  \en(\by;\btheta)
  =-\frac{1}{\log g}\sum_{i=1}^g\tau_i(\by;\btheta)
  \log\tau_i(\by;\btheta),
  \qquad 0<\en(\by;\btheta)\leq1.
\end{equation*}
We model the probability of a missing label as
\begin{equation}
  q(\by;\btheta,\bxi)
  =\Pr(M=1\mid\bY=\by,Z)
  =\logit^{-1}
  \left[
    \xi_0+\xi_1\log\{\en(\by;\btheta)\}
  \right],
  \qquad \xi_1\geq 0,
  \label{eq:q}
\end{equation}
where $\bxi=(\xi_0,\xi_1)\trans$. The mechanism is MAR since $M\perp Z\mid\bY$. Normalizing entropy by $\log g$ makes it comparable across numbers of classes. The intercept $\xi_0$ is the log odds of missingness at maximal entropy, and the constraint $\xi_1\geq0$ ensures that the missingness probability is nondecreasing in entropy. Since $q$ depends on $\btheta$, the class-model and missingness-model parameters are not distinct.

Let
\begin{equation*}
  \gamma(\btheta,\bxi)
  =\E\{q(\bY;\btheta,\bxi)\}
\end{equation*}
be the expected proportion of missing class labels.

\subsection{Likelihood-based estimation}\label{subsec:estimators}

Let
\begin{equation*}
  f_Y(\by;\btheta)
  =\sum_{i=1}^g\pi_i
  \phi_p(\by;\bmu+\bLambda\ba_i,\bSigma).
\end{equation*}
Using the factorization
\[
  f_{Y,Z}(\by,i;\btheta)
  =f_Y(\by;\btheta)\tau_i(\by;\btheta),
\]
the contribution of observation $j$ to the observed-data likelihood is
\begin{align*}
  L_j(\btheta,\bxi)
  ={}& f_Y(\by_j;\btheta)
  \left\{
    \prod_{i=1}^g
    \tau_i(\by_j;\btheta)^{z_{ij}}
  \right\}^{1-m_j}
  \\
  &\times
  q(\by_j;\btheta,\bxi)^{m_j}
  \{1-q(\by_j;\btheta,\bxi)\}^{1-m_j}.
\end{align*}
Therefore
\begin{align}
  \ell_{\mathrm{full}}(\btheta,\bxi)
  ={}&\sum_{j=1}^n\log f_Y(\by_j;\btheta)
  +\sum_{j=1}^n(1-m_j)\sum_{i=1}^g z_{ij}
  \log\tau_i(\by_j;\btheta)
  \notag\\
  &+\sum_{j=1}^n
  \left[
  m_j\log q_j+(1-m_j)\log(1-q_j)
  \right],
  \label{eq:full-loglike}
\end{align}
where $q_j=q(\by_j;\btheta,\bxi)$. The class-model likelihood used by the estimator ignoring the missingness mechanism (IG) is
\begin{equation}
  \ell_{\mathrm{ig}}(\btheta)
  =\sum_{j=1}^n\log f_Y(\by_j;\btheta)
  +\sum_{j=1}^n(1-m_j)\sum_{i=1}^g z_{ij}
  \log\tau_i(\by_j;\btheta).
  \label{eq:ig-loglike}
\end{equation}

All three estimators use the same Gaussian factor model but differ in their likelihoods or available labels:
\begin{enumerate}[label=\textup{(\roman*)},leftmargin=2.8em,itemsep=3pt]
\item \textbf{Full-likelihood estimator (Full).} Maximizes $\ell_{\mathrm{full}}(\btheta,\bxi)$ in \eqref{eq:full-loglike}, using the features, available labels and missing-label indicators.
\item \textbf{Ignoring missingness (IG).} Maximizes $\ell_{\mathrm{ig}}(\btheta)$ in \eqref{eq:ig-loglike} on the same partially classified sample as Full, omitting the parameter-dependent missingness term.
\item \textbf{Fully labelled benchmark (CC).} Uses all training labels to maximize
\begin{equation*}\ell_{\mathrm{CC}}(\btheta)
=\sum_{j=1}^{n}\sum_{i=1}^{g}z_{ij}^{\mathrm{CC}}
\log\{\pi_i\phi_p(\by_j;\bmu+\bLambda\ba_i,\bSigma)\}.
\end{equation*}
Here $z_{ij}^{\mathrm{CC}}=\mathbf{1}\{Z_j=i\}$ is the class indicator obtained from the complete training labels, including those withheld from Full and IG.
\end{enumerate}

\section{Structural properties of the model}\label{sec:theory}

\subsection{Posterior-preserving factor-score representation}

\begin{proposition}[Posterior-preserving low-dimensional representation]
\label{thm:exact-reduction}
Suppose that \(\bPsi\) is positive diagonal and \(\rank(\bLambda)=k\). Write $\bS=\bs(\bY)$ using \eqref{eq:score-K}.
Then
\[
  \bS\mid Z=i\sim N_k(\bK\ba_i,\bK),
\]
and
\begin{equation}
  \Pr(Z=i\mid\bY)=\Pr(Z=i\mid\bS),
  \qquad (i=1,\ldots,g).
  \label{eq:posterior-sufficiency}
\end{equation}
Consequently, Bayes' rule under the assumed model is unchanged when \(\bY\) is replaced by \(\bS\).
\end{proposition}

\begin{proof}
From \eqref{eq:marginal-class},
\(\bY-\bmu\mid Z=i\sim N_p(\bLambda\ba_i,\bSigma)\), so linear transformation gives
\[
  \E(\bS\mid Z=i)=\bK\ba_i,
  \qquad
  \Var(\bS\mid Z=i)=\bK.
\]
Moreover, under the common-covariance Gaussian model, the log discriminant for class $i$ is
\[
  \log\{\pi_i f_i(\by)\}
  =c(\by)+\log\pi_i
   +\ba_i\trans\bs(\by)
   -\frac12\ba_i\trans\bK\ba_i,
\]
where \(f_i\) is the class-conditional density and \(c(\by)\) does not depend on \(i\). Hence the posterior vector depends on \(\by\) only through \(\bs(\by)\), proving \eqref{eq:posterior-sufficiency}.
\end{proof}

By \eqref{eq:q}, entropy and the missingness probability also depend on $\bY$ only through $\bS$.

Orthogonal rotations of the factor loadings and class factor means leave the classifier and missingness probabilities unchanged.

\subsection{Information supplied by label availability}

Given an identified class mixture, the logistic coefficients $(\xi_0,\xi_1)$ are identifiable if $\log\{\en(\bY;\btheta)\}$ is not almost surely constant. This condition ensures variation in the entropy covariate of the missingness model. Following the information decomposition of \citet{wang2026uncertainty}, we examine the information contributed by the missing-label indicators in the factorized model after accounting for the unknown missingness coefficients.

Let $\bm\omega=(\btheta\trans,\bxi\trans)\trans$ in a locally identifiable parameterization. For one observation, write
\[
  \ell_{\mathrm{full},j}(\bm\omega)
  =\ell_{\mathrm{ig},j}(\btheta)+\ell_{M,j}(\bm\omega),
\]
where
\[
  \ell_{M,j}(\bm\omega)
  =M_j\log q_j+(1-M_j)\log(1-q_j).
\]

\begin{proposition}[Information from the missing-label pattern]
\label{thm:missingness-information}
Suppose the joint model is regular and correctly specified, with $0<q(\bY)<1$. Let $\bm s_{\mathrm{ig},j}$ denote the score of $\ell_{\mathrm{ig},j}$, augmented with zeros in the $\bxi$ coordinates, and let $\bm s_{M,j}$ denote the score of $\ell_{M,j}$. Then
\[
  \E(\bm s_{\mathrm{ig},j})=\bm0,
  \qquad
  \E(\bm s_{\mathrm{ig},j}\bm s_{M,j}\trans)=\bm0.
\]
If
\[
  \bm r(\bY)
  =\frac{\partial}{\partial\bm\omega}
    \logit\{q(\bY;\bm\omega)\},
\]
the missingness contribution to Fisher information is
\begin{equation}
  \bm I_M
  =\E\!\left[q(\bY)\{1-q(\bY)\}
    \bm r(\bY)\bm r(\bY)\trans\right]\succeq\bm0.
  \label{eq:missingness-information}
\end{equation}
Consequently, after profiling out $\bxi$, the additional information for $\btheta$ is the positive-semidefinite Schur complement
\begin{equation}
  \bm I_{M,\theta\cdot\xi}
  =\bm I_{M,\theta\theta}
   -\bm I_{M,\theta\xi}\bm I_{M,\xi\xi}^{-1}
    \bm I_{M,\xi\theta}\succeq\bm0,
  \label{eq:profile-information}
\end{equation}
whenever $\bm I_{M,\xi\xi}$ is nonsingular. At $\xi_1=0$, $q$ is constant in $\bY$, $\partial\logit(q)/\partial\btheta=\bm0$, and the additional information in \eqref{eq:profile-information} is zero.
\end{proposition}

\begin{proof}
Conditional on $\bY$, the Bernoulli score $\bm s_{M,j}$ has mean zero. Under MAR, conditional on $(\bY,M_j=0)$, the class label has probabilities $\tau_1(\bY),\ldots,\tau_g(\bY)$, so the conditional mean of the class-posterior score is also zero. These two facts give both score identities and their orthogonality. Moreover,
\[
  \bm s_{M,j}=\{M_j-q(\bY)\}\bm r(\bY),
\]
which yields \eqref{eq:missingness-information}. The Schur complement in \eqref{eq:profile-information} is positive semidefinite because it is the efficient information for $\btheta$ contributed by the Bernoulli model after projecting its score onto the nuisance score for $\bxi$. Finally, when $\xi_1=0$, the linear predictor no longer depends on entropy and hence has zero derivative with respect to $\btheta$.
\end{proof}

The missingness pattern can improve estimation efficiency for some parameter directions when $\bm I_{M,\theta\cdot\xi}$ is nonzero.

\section{Generalized EM estimation}\label{sec:estimation}

We use a generalized expectation--maximization (GEM) algorithm \citep{dempster1977maximum,meng1993maximum}, treating the unobserved class labels and factors as latent variables. The M-step includes the parameter-dependent missingness term.

\subsection{Low-rank likelihood evaluation}

For observation $j$, define
\[
  \bm r_j=\by_j-\bmu,
  \qquad
  \bm t_j=\bLambda\trans\bPsi^{-1}\bm r_j.
\]
Equations~\eqref{eq:woodbury}--\eqref{eq:det-lemma} give
\begin{align}
  \log\phi_p(\by_j;\bmu,\bSigma)
  =-\frac12\big[&p\log(2\pi)+\log|\bPsi|+\log|\bm C|
  \notag\\
  &+\bm r_j\trans\bPsi^{-1}\bm r_j
  -\bm t_j\trans\bm C^{-1}\bm t_j\big].
  \label{eq:base-density}
\end{align}
Moreover,
\begin{equation}
  \bs(\by_j)=\bm C^{-1}\bm t_j,
  \qquad
  \bK=\bm I_k-\bm C^{-1},
  \label{eq:score-K-fast}
\end{equation}
where the second identity follows by substituting \eqref{eq:woodbury} into \eqref{eq:score-K}. Hence
\begin{equation*}
  \log f_Y(\by_j;\btheta)
  =\log\phi_p(\by_j;\bmu,\bSigma)
   +\log\left(\sum_{i=1}^{g}\exp\{D_i(\by_j)\}\right).
\end{equation*}
The same discriminant scores give
\[
  \log\tau_{ij}
  =D_i(\by_j)
  -\log\left(\sum_{h=1}^{g}\exp\{D_h(\by_j)\}\right).
\]
We use Cholesky solves for computations involving $\bm C^{-1}$ in \eqref{eq:base-density} and \eqref{eq:score-K-fast}.

For stable entropy computation, let $\ell_{ij}=\log\tau_{ij}\leq0$ and evaluate
\begin{equation*}
  \log\{\en(\by_j;\btheta)\}
  =\log\left(
    \sum_{i:\ell_{ij}<0}
    \exp\{\ell_{ij}\}(-\ell_{ij})
  \right)
  -\log(\log g),
\end{equation*}
omitting zero contributions in floating-point evaluation. The Bernoulli likelihood terms are also evaluated in the log domain.

One low-rank observed-likelihood evaluation, including its gradient when required for the generalized M-step, costs
\begin{equation*}
  O\{npk+pk^2+nk^2+ngk\}
\end{equation*}
arithmetic operations. The terms correspond to forming the scores, constructing $\bm C$, solving the low-dimensional systems and evaluating the discriminant scores, with the $O(k^3)$ factorization cost absorbed by $O(pk^2)$ for $k\leq p$. Reverse-mode differentiation has the same leading order up to a constant factor. For fixed $g$ and $k$, the cost per evaluation is linear in $n$ and $p$.

The E-step can accumulate weighted factor moments in batches to avoid storing all $ng$ second-moment matrices. Total computational cost also depends on the number of block updates and GEM iterations.

\subsection{Expectation step}

At iteration $t$, let
\begin{equation}
  \tau_{ij}^{(t)}
  =\Pr(Z_j=i\mid\bY_j=\by_j;\btheta^{(t)})
  \label{eq:tau-iter}
\end{equation}
be evaluated from \eqref{eq:posterior}. Because $M\perp Z\mid\bY$, observing whether a label is missing does not further change the posterior class probabilities:
\begin{equation}
  \Pr(Z_j=i\mid\bY_j=\by_j,M_j;\btheta^{(t)},\bxi^{(t)})
  =\tau_{ij}^{(t)}.
  \label{eq:posterior-M-same}
\end{equation}
The conditional expectation of the class indicator is therefore
\begin{equation}
  w_{ij}^{(t)}
  =(1-m_j)z_{ij}+m_j\tau_{ij}^{(t)},
  \qquad
  \sum_{i=1}^g w_{ij}^{(t)}=1.
  \label{eq:class-weight}
\end{equation}

For the factor moments, define
\[
  \bm C^{(t)}
  =\bm I_k+\bLambda^{(t)\trans}
   \bPsi^{(t)-1}\bLambda^{(t)}.
\]
Conditional on $(\bY_j=\by_j,Z_j=i)$,
\begin{equation}
  \bU_j\mid\by_j,Z_j=i
  \sim
  N_k\{\bm h_{ij}^{(t)},[\bm C^{(t)}]^{-1}\},
  \label{eq:U-cond}
\end{equation}
where
\begin{align}
  \bm h_{ij}^{(t)}
  &=[\bm C^{(t)}]^{-1}
  \left[
    \ba_i^{(t)}
    +\bLambda^{(t)\trans}\bPsi^{(t)-1}
     (\by_j-\bmu^{(t)})
  \right]
  \label{eq:hij}\\
  &=\ba_i^{(t)}
  +[\bm C^{(t)}]^{-1}\bLambda^{(t)\trans}\bPsi^{(t)-1}
  \{\by_j-\bmu^{(t)}-\bLambda^{(t)}\ba_i^{(t)}\}.
  \notag
\end{align}
The required second moment is
\begin{equation}
  \bm H_{ij}^{(t)}
  =\E(\bU_j\bU_j\trans\mid\by_j,Z_j=i)
  =[\bm C^{(t)}]^{-1}
   +\bm h_{ij}^{(t)}\bm h_{ij}^{(t)\trans}.
  \label{eq:Hij}
\end{equation}
The factor moments are computed using $k\times k$ Cholesky solves.

These conditional moments determine the objective used in the subsequent generalized M-step. Up to an additive constant, the expected complete-data log likelihood for the factor model is
\begin{align*}
  Q_{\mathrm{FA}}^{(t)}(\btheta)
  ={}&\sum_{j=1}^n\sum_{i=1}^g
  w_{ij}^{(t)}
  \Bigg[
    \log\pi_i
    -\frac12\Big\{
      \tr(\bm H_{ij}^{(t)})
      -2\ba_i\trans\bm h_{ij}^{(t)}
      +\ba_i\trans\ba_i
    \Big\}
  \\
  &\quad
    -\frac12\log|\bPsi|
    -\frac12(\by_j-\bmu)\trans\bPsi^{-1}(\by_j-\bmu)
  \\
  &\quad
    +(\by_j-\bmu)\trans\bPsi^{-1}\bLambda\bm h_{ij}^{(t)}
    -\frac12\tr\left\{
      \bLambda\trans\bPsi^{-1}\bLambda\bm H_{ij}^{(t)}
    \right\}
  \Bigg].
\end{align*}
For the proposed estimator, the missing-label contribution is fully observed and is not averaged in the E-step:
\begin{equation*}
  \ell_M(\btheta,\bxi)
  =\sum_{j=1}^n
  \left[
    m_j\log q(\by_j;\btheta,\bxi)
    +(1-m_j)\log\{1-q(\by_j;\btheta,\bxi)\}
  \right].
\end{equation*}
The resulting conditional objective for the GEM algorithm is
\begin{equation}
  Q^{(t)}(\btheta,\bxi)
  =Q_{\mathrm{FA}}^{(t)}(\btheta)+\ell_M(\btheta,\bxi).
  \label{eq:Q-full}
\end{equation}

\subsection{Generalized M-step}

We optimize over unconstrained or simply bounded working parameters. Class probabilities are represented by logits $\bm\alpha$ with $\alpha_g=0$ and $\pi_i=\exp(\alpha_i)/\sum_h\exp(\alpha_h)$. Uniquenesses are parameterized as
\[
  \psi_r=\psi_{\min}+\log\left(1+\exp(\eta_r)\right),
\]
where $\psi_{\min}>0$ prevents a Heywood-type degeneracy. The slope constraint includes the uninformative case $\xi_1=0$.

For numerical stability, we bound the missingness coefficients by
\[
  -30\leq\xi_0\leq30,
  \qquad
  0\leq\xi_1\leq30.
\]
To enforce \eqref{eq:factor-centering} without a projection step, set $\bm b_g=\bm0$, define $\bar{\bm b}=\sum_i\pi_i\bm b_i$, and use
\begin{equation*}
  \ba_i=\bm b_i-\bar{\bm b},
  \qquad i=1,\ldots,g.
\end{equation*}
For any orthogonal matrix $\bm R$, replacing $\bLambda$ and $\ba_i$ by $\bLambda\bm R$ and $\bm R\trans\ba_i$, respectively, leaves the likelihood unchanged. We optimize the unrestricted loadings and rotate them only for reporting.

The standard factor-model updates provide starting proposals for the M-step. Define
\[
  n_i^{(t)}=\sum_{j=1}^n w_{ij}^{(t)},
  \qquad
  \bar{\bm h}_j^{(t)}=\sum_{i=1}^g w_{ij}^{(t)}\bm h_{ij}^{(t)},
  \qquad
  \bar{\bm H}_j^{(t)}=\sum_{i=1}^g w_{ij}^{(t)}\bm H_{ij}^{(t)}.
\]
Ignoring $\ell_M$ temporarily, the class-prior and latent-mean proposals are
\begin{equation}
  \pi_i^{\mathrm{FA}}=\frac{n_i^{(t)}}{n},
  \qquad
  \ba_i^{\mathrm{FA}}
  =\frac{1}{n_i^{(t)}}\sum_{j=1}^n
    w_{ij}^{(t)}\bm h_{ij}^{(t)}.
  \label{eq:FA-pi-a}
\end{equation}
For the measurement equation, set
\[
  \bm G^{(t)}
  =\sum_{j=1}^n
  \begin{pmatrix}
    1 & \bar{\bm h}_j^{(t)\trans}\\
    \bar{\bm h}_j^{(t)} & \bar{\bm H}_j^{(t)}
  \end{pmatrix},
  \qquad
  \bm T^{(t)}
  =\sum_{j=1}^n
  \by_j\begin{pmatrix}1&\bar{\bm h}_j^{(t)\trans}\end{pmatrix}.
\]
Provided $\bm G^{(t)}$ is nonsingular, the conditional maximizer is
\begin{equation}
  [\bmu^{\mathrm{FA}},\bLambda^{\mathrm{FA}}]
  =\bm T^{(t)}[\bm G^{(t)}]^{-1}.
  \label{eq:FA-mu-Lambda}
\end{equation}
Writing $\bm\lambda_r^{\mathrm{FA}\trans}$ for row $r$ of $\bLambda^{\mathrm{FA}}$, the uniqueness proposal is
\begin{align}
  \psi_r^{\mathrm{FA}}
  =\frac1n\sum_{j=1}^n\sum_{i=1}^g w_{ij}^{(t)}
  \Big[&(y_{jr}-\mu_r^{\mathrm{FA}})^2
  -2(y_{jr}-\mu_r^{\mathrm{FA}})
      \bm\lambda_r^{\mathrm{FA}\trans}\bm h_{ij}^{(t)}
  \notag\\
  &+\bm\lambda_r^{\mathrm{FA}\trans}
    \bm H_{ij}^{(t)}\bm\lambda_r^{\mathrm{FA}}\Big].
  \label{eq:FA-Psi}
\end{align}
Values below $\psi_{\min}$ are replaced by $\psi_{\min}$ in the proposal.

Starting from the current iterate and the factor-model proposal, we perform constrained block updates that increase $Q^{(t)}$. Entropy is recomputed whenever $\btheta$ changes. Conditional on $\btheta$, the $\bxi$ update is a concave, bounded logistic regression; the remaining blocks are updated numerically on the working-parameter scale.

If necessary, the centering constraint can be restored without changing the observed-data model. With $\bar{\ba}=\sum_i\pi_i\ba_i$, the recentered parameters are
\begin{equation}
  \bmu^{\mathrm{new}}=\bmu+\bLambda\bar{\ba},
  \qquad
  \ba_i^{\mathrm{new}}=\ba_i-\bar{\ba},
  \quad (i=1,\ldots,g).
  \label{eq:recentering}
\end{equation}
The transformation preserves the class means, covariance, posterior probabilities and missingness probabilities.

\begin{algorithmblock}{Generalized EM for the proposed estimator under entropy-based MAR}
\label{alg:gem}

\item Remove zero-variance coordinates. Standardize every retained
feature using the training-sample mean and standard deviation,
and apply the same transformation to validation and test samples.

\item Construct a classification-informed initial loading space
from the labelled observations, using the between-class mean
contrasts supplemented by the leading directions of the pooled
within-class residuals projected onto their orthogonal complement.
Initialize $(\bmu,\bLambda,\bPsi,\bm\pi,\ba_1,\ldots,\ba_g)$
from the labelled observations, subject to the identifiability
and positivity constraints.

\item Refine the initial factor-model parameters through five
EM iterations using the labelled observations, followed by
five additional EM iterations using all training feature vectors,
with the missing class memberships replaced by their posterior
expectations. Subsequently maximize the observed-data likelihood
ignoring the missingness mechanism to obtain
$\widehat{\btheta}_{\mathrm{IG}}$.

\item Set $\btheta^{(0)}=\widehat{\btheta}_{\mathrm{IG}}$ and
initialize $\bxi^{(0)}$ by constrained logistic regression of
the missing-label indicators on the log normalized posterior
entropies evaluated at $\btheta^{(0)}$, with $\xi_1\geq 0$.

\item At iteration $t$, compute $\tau_{ij}^{(t)}$,
$w_{ij}^{(t)}$, $\bm h_{ij}^{(t)}$, and $\bm H_{ij}^{(t)}$
from \eqref{eq:tau-iter}--\eqref{eq:Hij}.

\item Form the factor-model proposals
\eqref{eq:FA-pi-a}--\eqref{eq:FA-Psi};
map them to the constraint-preserving working parameterization.

\item Increase $Q^{(t)}(\btheta,\bxi)$ by cycling through
the global class/missingness block and fixed feature blocks.
Recompute entropy whenever $\btheta$ changes, and retain
only accepted conditional updates.

\item Apply \eqref{eq:recentering}, recompute
$\ell_{\mathrm{full}}$, and reject or step-halve any update
that decreases the observed-data log likelihood beyond
numerical tolerance.

\item Stop when the relative increment in the observed-data log likelihood
and the scaled projected-gradient norm satisfy their
prespecified tolerances. Otherwise return to Step 5, subject
to the prespecified optimization budget.

\item Return the final estimates
$(\widehat{\btheta}_{\mathrm{Full}},
\widehat{\bxi}_{\mathrm{Full}})$
and, if required, apply a fixed factor rotation for reporting.

\end{algorithmblock}

Increasing the conditional objective ensures likelihood ascent for a GEM update. A projected-gradient check is used to assess stationarity.

Algorithm~\ref{alg:gem} initializes Full at the IG estimate, using class-mean contrasts and within-class residual variation to construct the initial loading space. This sequential strategy incorporates the available labels, unlabelled features and missingness indicators in successive stages of estimation. For CC, the same classification-informed initialization uses all training labels.

\subsection{Factor-dimension selection}

We select the factor dimension by cross-validated classification error, aligning the choice of latent dimension with the predictive objective of the classifier.

Let $\widehat{R}_{m}^{(b)}(k)$ denote the cross-validated
misclassification rate for method $m$ with candidate factor
dimension $k$ in the $b$th repetition, where
$m\in\{\mathrm{CC},\mathrm{IG},\mathrm{Full}\}$.
The mean cross-validated classification error is defined as
\[
  \overline{R}_{m}(k)
  =
  \frac{1}{B}
  \sum_{b=1}^{B}
  \widehat{R}_{m}^{(b)}(k),
\]
where $B$ denotes the number of cross-validation repetitions.
The selected factor dimension is then given by
\begin{equation}
  \widehat{k}_{m}
  =
  \min\operatorname*{arg\,min}_{k\in\mathcal{K}}
  \overline{R}_{m}(k),
  \label{eq:factor_selection}
\end{equation}
where $\mathcal{K}$ is a common set of candidate factor
dimensions. The factor dimension is selected separately
for each method using identical cross-validation partitions.
The outer minimum resolves ties in favour of the smaller factor dimension.

We use the generating factor dimension in simulations except in the designated factor-dimension misspecification settings, and criterion \eqref{eq:factor_selection} in the real-data study.

\section{Monte Carlo study}\label{sec:simulation}

We investigate whether the efficiency gains associated with informative label missingness persist across different degrees of class separation, label availability and dimensionality. The study comprises 32 distinct configurations, including a missing-completely-at-random (MCAR) control and two settings with misspecified factor dimension. The comparison of Full with IG isolates the contribution of the missingness likelihood, while the comparison with CC addresses whether the information in the missing-label indicators can compensate for the loss of class labels.

\subsection{Simulation design}

Data are generated from the two-class Gaussian factor model in Section~\ref{sec:model}, with equal class priors, $\bmu=\bm{0}$, common covariance $\bSigma=\bLambda\bLambda\trans+\bPsi$, and latent means $\ba_1=\bm\delta/2$ and $\ba_2=-\bm\delta/2$. The squared Mahalanobis distance between the class means is
\begin{equation*}
  \Delta^2=\bm\delta\trans\bK\bm\delta.
\end{equation*}
For each replication, an orthonormal loading basis is obtained from a $p\times k$ matrix of independent standard normal variates, with the loading singular values set to $2.5(0.8)^{h-1}$, $h=1,\ldots,k$. The diagonal entries of $\bPsi$ are sampled without replacement from a grid of 5,000 equally spaced values on $[0.5,1.5]$. The direction of $\bm\delta$ is drawn uniformly on the unit sphere in the factor space and its length is scaled to achieve the prescribed $\Delta$. This calibration allows the feature and factor dimensions to vary without changing the population class separation.

Missing-label indicators are generated independently conditional on the features according to \eqref{eq:q}, with $\xi_0$ calibrated at the population level so that $\E\{q(\bY;\btheta,\bxi)\}=\gamma$. Thus, $\gamma$ denotes the expected rather than the realised missing-label proportion. When $\xi_1>0$, observations with higher posterior entropy are more likely to have missing labels; when $\xi_1=0$, the missingness probability is constant. In all settings, Full and IG receive the same partially classified training sample, whereas CC receives all the class labels of that sample. Features are centred and scaled using the training-sample means and standard deviations. The fitted factor dimension $k_{\mathrm{fit}}$ equals the generating dimension $k$ except in the two explicitly misspecified settings, and is common to the three methods within each setting.

The nine core configurations (C01--C09) examine class separation and missing-label proportion at $p=100$, feature dimension up to $p=800$, and factor dimension $k\in\{2,3,5\}$. The remaining 23 configurations extend the design along the following axes:
\begin{enumerate}[label=\textup{(\roman*)},leftmargin=2.8em,itemsep=2pt]
\item \textbf{Class separation (D01--D04) and missing-label proportion (M01--M02).} Extend the ranges to $\Delta\in[1,4]$ and $\gamma\in[0.1,0.7]$ at $p=100$, holding the other factors fixed within each comparison.
\item \textbf{Missingness informativeness (S01--S04).} Vary $\xi_1$ over $\{0,1,2,5\}$, together with the baseline C06 ($\xi_1=3$), at $(n,p,k,\Delta,\gamma)=(200,500,3,2.5,0.5)$. This includes an MCAR control at $\xi_1=0$.
\item \textbf{Sample size (N01--N03) and feature dimension (P01--P02).} Extend the sample-size range to $n\in\{100,200,400,800\}$ at $p=500$, and the feature-dimension range to $p\in\{100,300,500,800,1000,2000\}$ at $n=200$.
\item \textbf{Factor dimension (K01--K02) and misspecification (R01--R02).} Extend the correctly specified factor dimensions to $k\in\{1,2,3,5,8\}$ at $p=500$; separately, fit $k_{\mathrm{fit}}\in\{2,5\}$ when $k=3$.
\item \textbf{Joint variation (I01--I04).} Examine four combinations of $\Delta$ and $\gamma$ at $p=500$, including difficult classification with 70\% missing labels and stronger separation with moderate or high missingness.
\end{enumerate}
Tables~\ref{tab:sim-re} and \ref{tab:sim-extended} give the exact configurations. Shared baseline configurations are reused in the sensitivity comparisons rather than counted as additional experiments. 

\subsection{Classification efficiency}

For method $A\in\{\mathrm{CC},\mathrm{IG},\mathrm{Full}\}$, let $R_A$ denote the expected classification error over training samples. Under the generating two-class Gaussian model, Bayes' risk is $R^*=\Phi(-\Delta/2)$. We measure efficiency using excess classification risk, defining
\begin{equation*}
  \operatorname{RE}(A)=\frac{R_{\mathrm{CC}}-R^*}{R_A-R^*},
  \qquad A\in\{\mathrm{IG},\mathrm{Full}\}.
\end{equation*}
An RE greater than one indicates a smaller expected excess error than CC; for example, RE equal to two corresponds to a 50\% reduction in excess error.

For each fitted linear discriminant $d_{A,b}(\by)=c_{A,b}+\bm w_{A,b}\trans\by$ (expressed in the original feature coordinates), let $u_i=c_{A,b}+\bm w_{A,b}\trans(\bmu+\bLambda\ba_i)$ and $v=\bm w_{A,b}\trans\bSigma\bm w_{A,b}$. With class 1 assigned when $d_{A,b}(\by)\geq0$, the exact conditional classification error for $v>0$ is
\begin{equation*}
  \widehat r_{A,b}=\pi_1\Phi(-u_1/\sqrt{v})+\pi_2\Phi(u_2/\sqrt{v}).
\end{equation*}
A constant rule has error equal to the prior probability of the class not predicted. Evaluating the conditional risk analytically avoids test-sample Monte Carlo error.

For each configuration, 500 independent training samples are generated. Let $\mathcal{B}$ denote the replications with usable fits for all three methods and $B=|\mathcal{B}|$. We estimate relative efficiency by
\begin{equation*}
  \overline r_A=\frac{1}{B}\sum_{b\in\mathcal{B}}\widehat r_{A,b},
  \qquad
  \widehat{\operatorname{RE}}(A)=\frac{\overline r_{\rm CC}-R^*}{\overline r_A-R^*}.
\end{equation*}
The empirical RE is thus a ratio of mean excess risks. We also examine the distributions of replicate-level excess risks.

\subsection{Simulation results}

\begin{table}[!htbp]
\centering
\caption{Core simulation configurations, relative efficiencies and mean fitting times (seconds).}
\label{tab:sim-re}
\small
\setlength{\tabcolsep}{3.2pt}
\begin{tabular}{lrrrrrrrrrr}
\toprule
 &  &  &  &  &  & \multicolumn{2}{c}{Relative efficiency} & \multicolumn{3}{c}{Time (s)} \\
\cmidrule(lr){7-8}\cmidrule(lr){9-11}
ID & $n$ & $p$ & $k$ & $\Delta$ & $\gamma$ & IG & Full & CC & IG & Full \\
\midrule
C01 & 200 & 100 & 3 & 1.5 & 0.30 & 0.704 & \textbf{1.397} & 0.053 & 0.058 & 0.129 \\
C02 & 200 & 100 & 3 & 2.5 & 0.30 & 0.551 & \textbf{1.724} & 0.099 & 0.131 & 0.336 \\
C03 & 200 & 100 & 3 & 1.5 & 0.50 & 0.498 & \textbf{1.604} & 0.091 & 0.121 & 0.262 \\
C04 & 200 & 100 & 3 & 2.5 & 0.50 & 0.381 & \textbf{1.929} & 0.124 & 0.188 & 0.472 \\
C05 & 200 & 300 & 3 & 2.5 & 0.50 & 0.457 & \textbf{1.326} & 0.282 & 0.412 & 1.436 \\
C06 & 200 & 500 & 3 & 2.5 & 0.50 & 0.533 & \textbf{1.259} & 0.451 & 0.705 & 2.992 \\
C07 & 200 & 800 & 3 & 2.5 & 0.50 & 0.624 & \textbf{1.161} & 0.824 & 1.253 & 6.682 \\
C08 & 200 & 500 & 2 & 2.5 & 0.50 & 0.537 & \textbf{1.292} & 0.398 & 0.535 & 1.534 \\
C09 & 200 & 500 & 5 & 2.5 & 0.50 & 0.579 & \textbf{1.189} & 0.678 & 1.332 & 7.897 \\
\bottomrule
\end{tabular}
\par\smallskip\parbox{0.98\linewidth}{\footnotesize In all core settings, $\xi_1=3$ and $k_{\rm fit}=k$. CC has RE equal to one by definition. Bold denotes RE above one. Full fitting times include IG initialisation.}
\end{table}

\begin{table}[!htbp]
\centering
\caption{Extended simulation configurations, relative efficiencies and mean fitting times (seconds).}
\label{tab:sim-extended}
\small
\setlength{\tabcolsep}{3.2pt}
\begin{tabular}{lrrrrrrrrrrr}
\toprule
 &  &  &  &  &  &  & \multicolumn{2}{c}{Relative efficiency} & \multicolumn{3}{c}{Time (s)} \\
\cmidrule(lr){8-9}\cmidrule(lr){10-12}
ID & $n$ & $p$ & $k/k_{\rm fit}$ & $\Delta$ & $\gamma$ & $\xi_1$ & IG & Full & CC & IG & Full \\
\midrule
D01 & 200 & 100 & 3/3 & 1 & 0.50 & 3 & 0.572 & \textbf{1.242} & 0.091 & 0.110 & 0.239 \\
D02 & 200 & 100 & 3/3 & 2 & 0.50 & 3 & 0.399 & \textbf{1.718} & 0.104 & 0.144 & 0.332 \\
D03 & 200 & 100 & 3/3 & 3 & 0.50 & 3 & 0.426 & \textbf{2.075} & 0.130 & 0.208 & 0.634 \\
D04 & 200 & 100 & 3/3 & 4 & 0.50 & 3 & 0.709 & \textbf{2.299} & 0.150 & 0.232 & 0.944 \\
\addlinespace[2pt]
M01 & 200 & 100 & 3/3 & 2.5 & 0.10 & 3 & 0.851 & \textbf{1.347} & 0.119 & 0.133 & 0.366 \\
M02 & 200 & 100 & 3/3 & 2.5 & 0.70 & 3 & 0.252 & \textbf{1.764} & 0.114 & 0.233 & 0.563 \\
\addlinespace[2pt]
S01 & 200 & 500 & 3/3 & 2.5 & 0.50 & 0 & 0.809 & 0.806 & 0.493 & 0.601 & 0.779 \\
S02 & 200 & 500 & 3/3 & 2.5 & 0.50 & 1 & 0.679 & \textbf{1.044} & 0.466 & 0.628 & 1.193 \\
S03 & 200 & 500 & 3/3 & 2.5 & 0.50 & 2 & 0.566 & \textbf{1.181} & 0.456 & 0.683 & 1.597 \\
S04 & 200 & 500 & 3/3 & 2.5 & 0.50 & 5 & 0.531 & \textbf{1.360} & 0.464 & 0.745 & 5.816 \\
\addlinespace[2pt]
N01 & 100 & 500 & 3/3 & 2.5 & 0.50 & 3 & 0.533 & \textbf{1.186} & 0.292 & 0.569 & 3.034 \\
N02 & 400 & 500 & 3/3 & 2.5 & 0.50 & 3 & 0.546 & \textbf{1.274} & 1.019 & 1.183 & 2.875 \\
N03 & 800 & 500 & 3/3 & 2.5 & 0.50 & 3 & 0.571 & \textbf{1.308} & 2.622 & 2.838 & 6.108 \\
\addlinespace[2pt]
P01 & 200 & 1000 & 3/3 & 2.5 & 0.50 & 3 & 0.639 & \textbf{1.141} & 1.153 & 1.772 & 10.616 \\
P02 & 200 & 2000 & 3/3 & 2.5 & 0.50 & 3 & 0.727 & \textbf{1.126} & 3.657 & 5.548 & 30.475 \\
\addlinespace[2pt]
K01 & 200 & 500 & 1/1 & 2.5 & 0.50 & 3 & 0.551 & \textbf{1.340} & 0.222 & 0.399 & 0.912 \\
K02 & 200 & 500 & 8/8 & 2.5 & 0.50 & 3 & 0.592 & \textbf{1.101} & 0.907 & 2.519 & 15.186 \\
\addlinespace[2pt]
R01 & 200 & 500 & 3/2 & 2.5 & 0.50 & 3 & 0.688 & \textbf{1.263} & 0.407 & 0.555 & 1.974 \\
R02 & 200 & 500 & 3/5 & 2.5 & 0.50 & 3 & 0.418 & \textbf{1.228} & 0.746 & 1.353 & 6.358 \\
\addlinespace[2pt]
I01 & 200 & 500 & 3/3 & 1.5 & 0.70 & 3 & 0.406 & \textbf{1.186} & 0.442 & 0.645 & 1.236 \\
I02 & 200 & 500 & 3/3 & 2.5 & 0.70 & 3 & 0.409 & \textbf{1.202} & 0.461 & 0.951 & 3.320 \\
I03 & 200 & 500 & 3/3 & 3.5 & 0.30 & 3 & 0.743 & \textbf{1.277} & 0.526 & 0.744 & 5.029 \\
I04 & 200 & 500 & 3/3 & 3.5 & 0.70 & 3 & 0.719 & \textbf{1.332} & 0.551 & 1.191 & 4.175 \\
\bottomrule
\end{tabular}
\par\smallskip\parbox{0.98\linewidth}{\footnotesize CC has RE equal to one by definition. Bold denotes RE above one. Full fitting times include IG initialisation.}
\end{table}

\paragraph{Overall performance and core comparisons.}
Across the 31 configurations with informative missingness ($\xi_1>0$), the empirical mean risks satisfy $\overline r_{\rm Full}<\overline r_{\rm CC}<\overline r_{\rm IG}$. Full attains RE values of 1.044--2.299, corresponding to reductions of 4.2\%--56.5\% in mean excess risk relative to CC. IG has RE below one in all 32 configurations (range 0.252--0.851).

\begin{figure}[!ht]
\centering
\includegraphics[width=\linewidth]{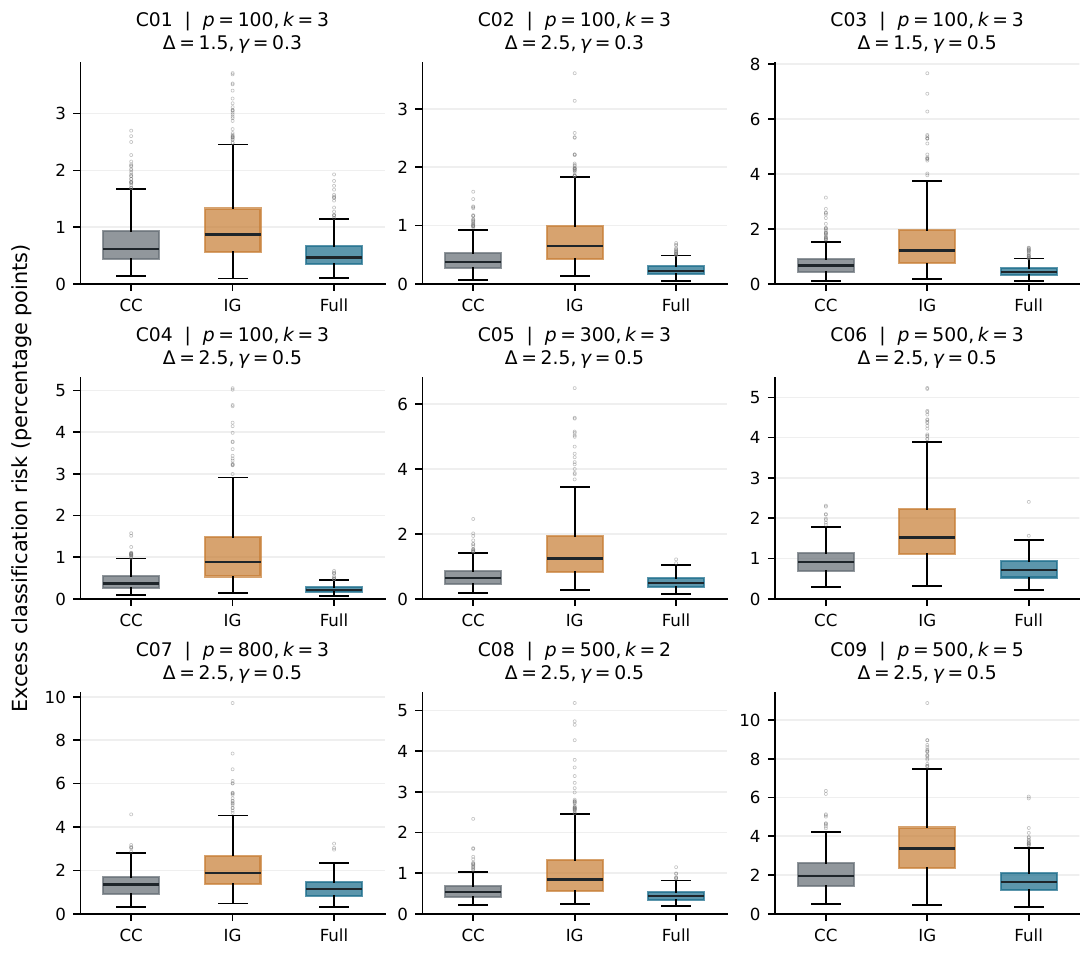}
\caption{Distributions of replicate-level excess classification risks (percentage points above Bayes' risk) for CC, IG and Full in the nine core configurations. Boxes show the median and interquartile range; whiskers extend to the most extreme observations within 1.5 times the interquartile range of the box, and points denote observations beyond the whiskers. Vertical scales vary across panels.}
\label{fig:sim-core-box}
\end{figure}

In the nine core configurations, Full achieves RE values of 1.161--1.929, compared with 0.381--0.704 for IG. At $p=100$ and $\Delta=2.5$, raising $\gamma$ from 0.30 to 0.50 increases the RE of Full from 1.724 to 1.929, while IG decreases from 0.551 to 0.381. In C04, the mean classification risks of CC, IG and Full are 0.10992, 0.11688 and 0.10787, respectively. The RE of Full is 1.929, corresponding to a 48.2\% reduction in excess risk. Figure~\ref{fig:sim-core-box} displays the replicate-level excess risks, complementing the mean-based efficiencies by showing variation across training samples.

\begin{figure}[!ht]
\centering
\includegraphics[width=\linewidth,height=0.82\textheight,keepaspectratio]{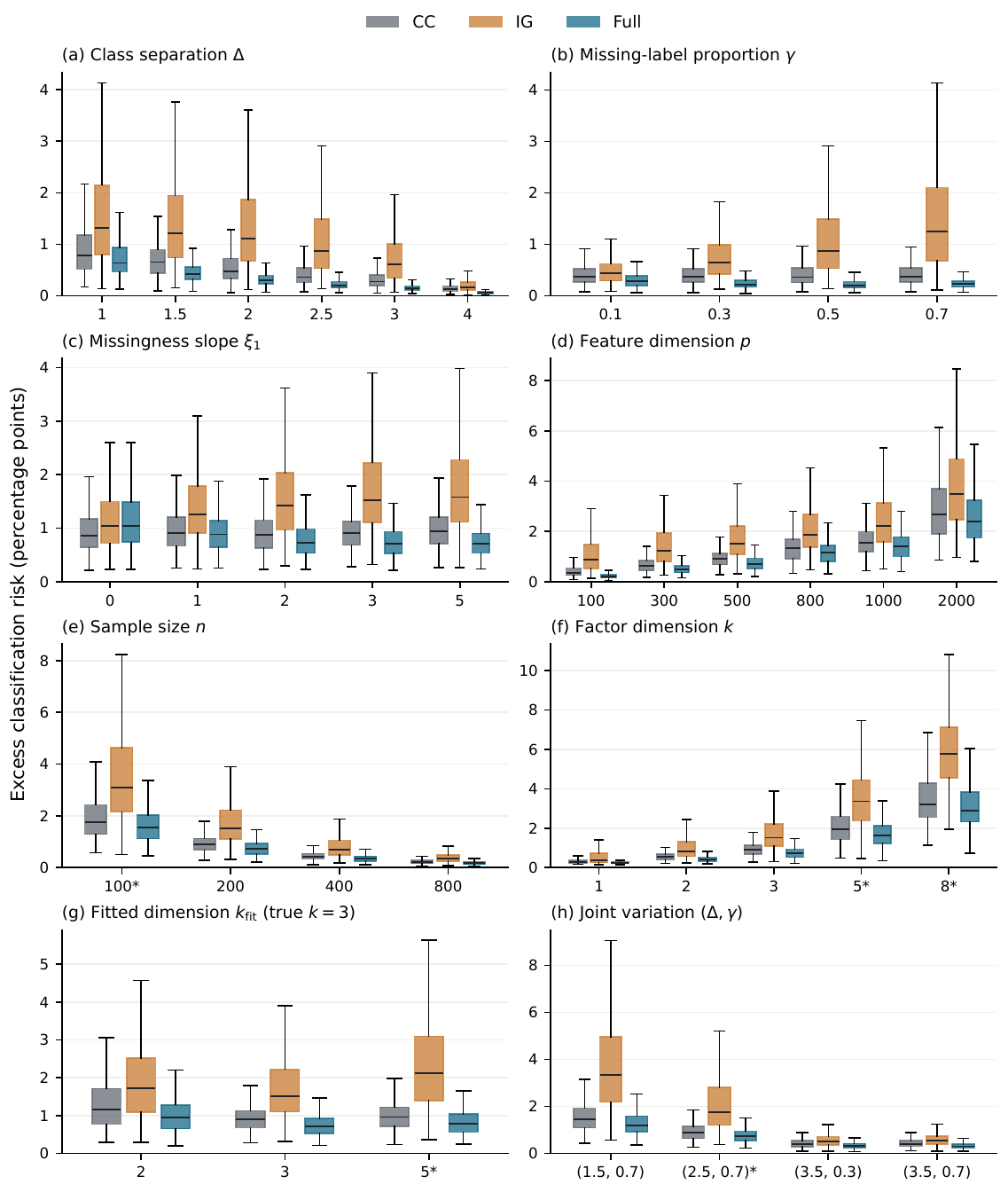}
\caption{Distributions of replicate-level excess classification risks (percentage points above Bayes' risk) for CC, IG and Full across eight sensitivity comparisons: (a) class separation, (b) missing-label proportion, (c) missingness slope, (d) feature dimension, (e) sample size, (f) correctly specified factor dimension, (g) fitted factor dimension when $k=3$, and (h) joint variation in class separation and missing-label proportion. Shared baseline configurations are reused. Boxes show medians and interquartile ranges, whiskers follow the 1.5-interquartile-range convention, and individual outlier markers are omitted for clarity. Vertical scales vary across panels. Asterisks denote settings with fewer than 500 usable replications.}
\label{fig:sim-sensitivity-box}
\end{figure}

\paragraph{The role of informative missingness.}
The slope experiment provides a direct numerical assessment of the mechanism underlying the apparent paradox. Holding $n$, $p$, $k$, $\Delta$ and $\gamma$ fixed, the RE of Full increases from 0.806 at $\xi_1=0$ to 1.044, 1.181, 1.259 and 1.360 at $\xi_1=1,2,3,5$, respectively (Table~\ref{tab:sim-extended}). The corresponding RE of IG decreases from 0.809 to 0.531. Figure~\ref{fig:sim-sensitivity-box} displays the distributions of excess risks across these and the other sensitivity settings. Under MCAR, the mean risk of Full exceeds that of CC by 0.002270, while the difference between Full and IG is 0.000051. The two partially labelled methods have nearly identical mean risks under MCAR, with neither outperforming CC. The transition from RE below one to RE above one as the slope increases is consistent with the information decomposition in Section~\ref{sec:theory}: the missingness indicators provide information about the class-model parameters when label availability depends on posterior uncertainty, but no such information is supplied by a constant missingness probability. The numerical advantage is therefore not a generic consequence of fitting a more elaborate likelihood.

\paragraph{Class separation and missing-label proportion.}
At $(n,p,k,\gamma,\xi_1)=(200,100,3,0.5,3)$, the RE of Full increases from 1.242 at $\Delta=1$ to 2.299 at $\Delta=4$. The latter corresponds to a 56.5\% reduction in excess risk, although the absolute classification-error difference is small because Bayes' risk is already low. At $\Delta=2.5$ and $p=100$, the RE of Full is 1.347, 1.724, 1.929 and 1.764 for $\gamma=0.1,0.3,0.5,0.7$, respectively, while IG decreases from 0.851 to 0.252. Full retains its advantage at the largest missing-label proportion, but its RE need not increase monotonically with $\gamma$. This distinction reflects the interplay between losing class labels and gaining information from their availability.

\paragraph{Feature and sample dimensions.}
For fixed $(n,k,\Delta,\gamma,\xi_1)=(200,3,2.5,0.5,3)$, the RE of Full decreases from 1.929 at $p=100$ to 1.126 at $p=2000$. Even at $p/n=10$, the mean errors of Full, CC and IG are 0.13127, 0.13449 and 0.14533, respectively. The RE of Full is 1.126, a reduction of about 11.2\% in excess risk compared with CC. Thus, while the relative efficiency gain diminishes as the feature dimension increases at fixed sample size, it persists in a substantially more demanding high-dimensional regime. At fixed $p=500$, the RE of Full increases from 1.186 at $n=100$ to 1.308 at $n=800$, with intermediate values of 1.259 and 1.274. The comparison supports a finite-sample efficiency advantage over the range of sample sizes examined; it does not constitute an asymptotic result.

\paragraph{Factor dimension and misspecification.}
For correctly specified dimensions $k=1,2,3,5,8$, the RE estimates of Full are 1.340, 1.292, 1.259, 1.189 and 1.101, respectively. To distinguish the effect of increasing the true factor dimension from choosing an incorrect fitted dimension, we also hold the generating dimension at $k=3$ and fit $k_{\rm fit}=2$ or 5. Full achieves RE values of 1.263 and 1.228, respectively, relative to CC fitted at the same misspecified dimension. These results suggest that the observed efficiency advantage is not restricted to the correctly specified factor dimension in the two settings studied; they do not imply that misspecification leaves absolute classification risk unchanged.

\paragraph{Joint variation.}
In the four additional separation--missingness combinations at $p=500$, Full achieves RE values of 1.186--1.332. In particular, with $\Delta=1.5$ and $\gamma=0.7$ (I01), Full attains RE of 1.186 compared with 0.406 for IG. With $\Delta=3.5$ and $\gamma=0.7$ (I04), the respective RE values are 1.332 and 0.719. The boxplots in Figure~\ref{fig:sim-sensitivity-box} illustrate the variability of the classifiers across these settings as well as the overlap in their replicate-level risk distributions.

\paragraph{Computational time.}
Tables~\ref{tab:sim-re} and \ref{tab:sim-extended} report mean elapsed fitting times per replication in seconds, using the replications included in the risk summaries. Full includes the cost of its IG initialisation. The experiments were conducted on a 64-bit Windows system with an Intel processor (24 logical cores), using 12 parallel workers. The total elapsed time for the Monte Carlo study was approximately 4.87 hours, including data generation and other simulation overhead. At $n=200$, $k=3$, $\Delta=2.5$, $\gamma=0.5$ and $\xi_1=3$, the mean fitting times for CC, IG and Full increase from 0.124, 0.188 and 0.472 seconds at $p=100$ to 3.657, 5.548 and 30.475 seconds at $p=2000$, respectively. Thus, the efficiency gains in classification come at an additional computational cost, which becomes more pronounced as the feature dimension increases. These timings are empirical measurements under the stated computing environment, rather than hardware-independent complexity estimates.

Taken together, the simulations support the central claim that explicitly modelling uncertainty-dependent label missingness can improve classification beyond the fully labelled benchmark under the Gaussian factor model. The MCAR control distinguishes the informative mechanism from ordinary label loss, while the expanded dimensionality and misspecification experiments characterize the scope and limitations of the observed gains. The conclusions apply to the configurations studied.
\FloatBarrier

\section{Cortical interneuron classification}
\label{sec:interneuron}

\subsection{Data description}

We illustrate the proposed approach using the morphological images of cortical GABAergic interneurons described by \citet{mihaljevic2019classification}. In this study, expert assessments are available for 320 neurons, allowing label availability to be defined in terms of agreement among annotators. The classification task considered here distinguishes intralaminar from translaminar interneurons according to the distribution of their axonal arborization relative to cortical layers. Neurons with morphological characteristics that do not clearly distinguish the two classes may be more difficult to classify consistently. The dataset is therefore relevant to the present framework, in which the absence of a reliable label may convey information about classification uncertainty. Of the original 320 neurons, we exclude 16 for which at least 21 of the 42 experts selected neither of the two classes. Reference classifications for the remaining $n=304$ neurons are obtained by comparing the numbers of intralaminar and translaminar assessments among the 42 experts, giving 178 intralaminar and 126 translaminar neurons. These expert-derived reference classifications provide the common evaluation labels for all three classifiers.

To construct the partially classified sample, we use the assessments of a fixed panel of five experts. A class label is retained only if all five experts agree on one of the two classes; otherwise, the label is treated as missing. This procedure gives 174 labelled and 130 unlabelled observations, corresponding to a missing-label proportion of 42.76\%. The resulting missingness pattern reflects agreement among the five experts. Observations with ambiguous morphological characteristics may be more likely to elicit disagreement, providing an empirical motivation for the entropy-based model in \eqref{eq:q}. Each morphological image is represented by a $32\times32$ greyscale pixel array, giving 1,024 initial features. Within each training fold, the 800 pixels with the largest sample variances are retained and standardized, using the corresponding training-fold means and standard deviations. The same feature selection and transformation are then applied to the validation fold. Thus, the effective feature dimension is $p=800$, which exceeds both the total sample size and the size of the training sample in each fold. The factor representation provides a parsimonious alternative to estimation of an unrestricted Gaussian covariance matrix in this setting.

\subsection{Evaluation}

As in the Monte Carlo study, we compare the three likelihood-based classifiers CC, IG, and Full, all of which share the Gaussian factor structure in Section~\ref{sec:model}. CC is fitted using the reference training labels obtained from the 42 experts, whereas IG and Full use the partially classified training sample constructed from the five-expert panel. Both partially labelled procedures use all training feature vectors, including those for which the panel does not provide a unanimous class label. IG omits the missingness likelihood, while Full models the observed indicators of label availability through the entropy-based mechanism. The two partially labelled procedures differ in their treatment of the missingness term. Of the 174 observed panel labels, 173 agree with the corresponding reference classifications and one differs.

Predictive performance is assessed using $B=200$ repetitions of stratified five-fold cross-validation. Within each repetition, identical fold allocations are used for all three methods and all candidate factor dimensions. Stratification is based on label availability and the observed classes. For each held-out fold, the fitted posterior class probabilities given the feature vector determine the predicted classes. Reference labels of the held-out neurons are used to calculate classification errors.

We consider the candidate factor dimensions $\mathcal K=\{2,3,4,5,6\}$. For each method $m\in\{\mathrm{CC},\mathrm{IG},\mathrm{Full}\}$ and each candidate $k$, let $\widehat R_m^{(b)}(k)$ denote the proportion of the 304 neurons misclassified in the held-out predictions of repetition $b$. The mean classification error over the 200 repetitions is computed as in Section~\ref{sec:estimation}, and the factor dimension is selected separately for each method using criterion \eqref{eq:factor_selection}. This criterion permits the three estimators to select different dimensions from the same candidate set, with ties resolved in favour of the smaller dimension. For each method, we report the minimum mean error over the candidate dimensions using the same cross-validation results for selection and evaluation.

\subsection{Classification results}

\begin{table}[!ht]
\centering
\caption{Mean predictive error rates (\%) for the interneuron data over 200 repetitions of five-fold cross-validation. Parentheses contain standard deviations across repetitions. Bold entries indicate the minimum mean error for each method.}
\label{tab:interneuron-results}
\begin{tabular}{cccc}
\hline
Factor dimension & CC & IG & Full \\
\hline
2 & 11.27 (1.10) & 11.74 (1.03) & 11.72 (0.98) \\
3 & 10.36 (0.62) & 10.14 (0.87) & 10.40 (0.79) \\
4 & 10.40 (0.59) & 10.91 (0.77) & 10.85 (0.68) \\
5 & 10.23 (0.79) & \textbf{9.40} (1.35) & 8.94 (1.10) \\
6 & \textbf{8.88} (0.79) & \textbf{9.40} (1.27) & \textbf{8.36} (0.76) \\
Selected $k$ & 6 & 5 & 6 \\
\hline
\end{tabular}
\end{table}

Table~\ref{tab:interneuron-results} reports the mean classification errors and their standard deviations over the 200 repetitions for each candidate factor dimension. The minimum mean errors of Full, CC and IG are 8.36\%, 8.88\% and 9.40\%, respectively. Under the stated selection criterion, Full and CC select $k=6$, while IG selects $k=5$. Full reduces the minimum mean error by 0.52 percentage points relative to CC and by 1.04 percentage points relative to IG, corresponding to relative reductions of 5.85\% and 11.06\%, respectively.

The comparison across factor dimensions provides additional insight into the performance of the three classifiers. At $k=2$, their mean error rates are relatively similar, ranging from 11.27\% to 11.74\%. At $k=3$, IG achieves the lowest mean error (10.14\%), compared with 10.36\% for CC and 10.40\% for Full. At $k=4$, CC achieves the lowest mean error (10.40\%). For the larger factor dimensions, Full achieves the lowest mean errors. At $k=5$, Full achieves a mean error of 8.94\%, compared with 9.40\% for IG and 10.23\% for CC. At $k=6$, Full attains its lowest mean error of 8.36\%, compared with 8.88\% for CC and 9.40\% for IG. At both $k=5$ and $k=6$, Full has a lower mean error than IG at the same factor dimension. The standard deviations in Table~\ref{tab:interneuron-results} describe the variation in predictive performance across different cross-validation partitions of the same dataset. At $k=6$, these are 0.76, 0.79 and 1.27 percentage points for Full, CC and IG, respectively. Full thus exhibits the smallest variation across the repeated partitions at $k=6$.

The ordering of the minimum mean error rates is consistent with the pattern observed in the Monte Carlo study. In the interneuron application, label availability is determined by agreement within a fixed expert panel. The improvement over IG at the larger factor dimensions illustrates the potential predictive value of incorporating this source of information into the factor-model likelihood.

\section{Discussion}\label{sec:discussion}

We have extended the entropy-based MAR framework of \citet{ahfock2020apparent,ahfock2023semi} to high-dimensional SSL using a shared Gaussian factor model. The proposed factor representation is embedded in the joint likelihood for the features, available labels and missingness indicators. Under the assumed model, a common low-dimensional score preserves Bayes' rule and determines the entropy-based missingness probability. The resulting GEM algorithm avoids $p\times p$ covariance matrix inversions. The simulations show that accounting for informative label missingness can improve classification even relative to a fully labelled benchmark, although the relative advantage decreases with increasing $p$ in the settings considered. The cortical interneuron study illustrates a similar ordering when label availability is determined by expert agreement. These findings are consistent with the apparent paradox of \citet{ahfock2020apparent}: the information conveyed by missing-label indicators can, under suitable conditions, offset the information lost through missing labels. The expanded simulations examine a range of class separations, missing-label proportions, missingness slopes, sample sizes and feature dimensions up to $p/n=10$, together with two factor-dimension misspecification settings. Full has lower mean risk than both comparators in the 31 informative-missingness settings, whereas under MCAR its risk is comparable to IG and exceeds that of CC. The interneuron study uses expert-derived reference labels for retrospective factor-dimension selection and evaluation on the same cross-validation partitions. The entropy-based MAR mechanism remains a working model for these data, and prospective assessment would benefit from independent evaluation after factor-dimension selection. Future work could examine data-driven factor-dimension selection using partially classified data, alternative covariance structures and missingness mechanisms, and still larger $p/n$ ratios. High-dimensional asymptotic analysis would complement the finite-sample findings.

\section*{CRediT authorship contribution statement}
Jinran Wu: Writing -- review \& editing, Writing -- original draft, Visualisation, Software, Methodology, Formal analysis, Conceptualisation. You-Gan Wang: Writing -- review \& editing. Geoffrey J. McLachlan: Supervision, Investigation, Conceptualisation, Methodology, Writing -- review \& editing, Funding acquisition.

\section*{Disclosure statement}
The authors report no potential conflict of interest.

\section*{Funding}
This work was supported by the Australian Research Council [DP230101671].

\section*{Data and code availability statement}
The cortical interneuron data described by \citet{mihaljevic2019classification} are publicly available at \url{https://doi.org/10.6084/m9.figshare.c.4574186}. The R code and results for the Monte Carlo study are available at \url{https://github.com/wujrtudou/FactorSSL}.

\bibliographystyle{apalike}
\bibliography{refs}

\end{document}